\documentclass[aps,prc,reprint,nolongbibliography,superscriptaddress,amsmath,amssymb,floatfix]{revtex4-2}
\usepackage[T1]{fontenc}
\usepackage{newtxtext}
\usepackage{newtxmath}
\usepackage{graphicx}
\usepackage{bm}
\usepackage[dvipsnames]{xcolor}
\usepackage{hyperref}
\hypersetup{colorlinks=true,linkcolor=blue,citecolor=blue,urlcolor=blue,
  pdfborder={0 0 0},bookmarksopen=true}

\newcommand{\nuc}[2]{$^{#1}$#2}
\newcommand{\PD}{\langle\Phi_P|\Phi_D\rangle}
\newcommand{\Sbare}{S_X}
\newcommand{\Hth}{\mathrm{HF}}
\newcommand{\Nsh}{N_{\mathrm{sh}}}

\begin{document}
\title{Nuclear shapes probed by $\alpha$-decay spectroscopy: The case of Po--Pb transitions}

\author{Shulin Tang}
\affiliation{School of Physics, Nanjing University of Science and Technology, Nanjing 210094, China}
\author{Yibin Qian}
\email[Contact author: ]{qyibin@njust.edu.cn}
\affiliation{School of Physics, Nanjing University of Science and Technology, Nanjing 210094, China}
\author{Chong Qi}
\affiliation{Department of Physics, Royal Institute of Technology (KTH), SE-10691 Stockholm, Sweden}
\author{Ramon A. Wyss}
\affiliation{Department of Physics, Royal Institute of Technology (KTH), SE-10691 Stockholm, Sweden}
\author{Roberto J. Liotta}
\affiliation{Department of Physics, Royal Institute of Technology (KTH), SE-10691 Stockholm, Sweden}

\date{December 29, 2026}

\begin{abstract}
Shape coexistence in neutron-deficient nuclei is sensitively probed by the hindrance factors of $\alpha$ decay, which reflect how closely the parent resembles each of the coexisting $0^+$ states in the daughter. The $\alpha$ decays of Po isotopes are well suited for this purpose, as they populate both the spherical ground state and deformed $0^+$ states of the Pb daughters. However, previous microscopic studies of these decays relied on Bardeen--Cooper--Schrieffer pairing, which lacks a definite particle number, and placed the parent at a single deformation. We therefore employ variation after particle-number projection, which reveals that \nuc{186}{Pb} changes abruptly with deformation from the closed-shell to the intruder configuration. With a single parent deformation, the calculated values still deviate from experiment by up to several orders of magnitude. Since the light Po isotopes are soft, the parent ground state is described by a five-dimensional collective Hamiltonian with no parameter adjusted to decay data. The measured rise of the hindrance factors for the oblate $0^+$ states from \nuc{190}{Po} to \nuc{198}{Po} is then reproduced with or without projection, and the same Hamiltonian describes the measured $E2$ transition strengths of the parents. The hindrance factors thus probe the shape fluctuations of the parent ground state rather than a single deformation.
\end{abstract}

\maketitle

\textit{Introduction.}---Atomic nuclei can exhibit states associated with
different intrinsic shapes at similar excitation energies, a phenomenon
known as shape coexistence. It reflects the competition between the shell
gaps, which favor sphericity, and the collective correlations of the valence
nucleons, which drive deformation~\cite{Wood1992,HeydeWood2011,Garrett2022}. The neutron-deficient nuclei around $Z=82$ offer an ideal testing ground for
such competition, since near the neutron midshell oblate, prolate, and
spherical configurations give rise to low-lying $0^+$ states whose order
changes from one isotope to the next~\cite{Julin2001,Bree2014}. In the Pb
isotopes the oblate and prolate states are associated with the excitation of
one and two proton pairs across the $Z=82$ shell
gap~\cite{HeydeWood2011,Andreyev2000}. The mixing
of these configurations is a central issue for microscopic descriptions of
shape coexistence~\mbox{\cite{Nazarewicz1993,Bender2004,HeydeWood2011}}.

In this respect, \mbox{$\alpha$} decay provides a sensitive probe of configuration
mixing~\mbox{\cite{HeydeWood2011,Wauters1994}}, as illustrated by the triplet of
\mbox{$0^+$} states identified in \mbox{\nuc{186}{Pb}} through the decay of
\mbox{\nuc{190}{Po}}~\mbox{\cite{Andreyev2000}}. The \mbox{$\alpha$}-decay width factorizes into the barrier
penetrability~\mbox{\cite{Gamow1928,Rasmussen1959,Qi2009}} and a reduced width,
which is determined by the formation amplitude of the \mbox{$\alpha$} particle from
two protons and two neutrons near the Fermi
surface~\mbox{\cite{Mang1964,LovasReview1998,DelionBook2010,QiPPNP2019}}. When a
decay feeds both the ground state and an excited $0^+$ state of the daughter
nucleus, the ratio of the two reduced widths defines the hindrance factor
(HF)~\cite{VanDuppenHuyse2000}, where the experimental reduced widths are obtained from the measured partial widths with spherical penetrabilities~\cite{Rasmussen1959,WautersPRL1994}. The HF is governed by the resemblance of the
parent ground state to each of the two daughter states and hence by their
mixing. Among the hindrance factors measured in the $Z=82$
region~\mbox{\cite{WautersPRL1994,Wauters1994,Andreyev2000,VandeVel2003}}, those for
the decays of \nuc{190-198}{Po} to the oblate $0^+$ states of the Pb
daughters vary systematically, with $\log_{10}\Hth$ rising from $-0.24$ to
$0.51$~\cite{VandeVel2003}. This trend has been attributed to an increasing
contribution of deformed proton configurations to the ground states of the
lighter isotopes~\cite{VandeVel2003}, with mixing amplitudes adjusted to the
hindrance factors themselves~\cite{Delion1996}.

\begin{figure*}[t]
\includegraphics[width=\textwidth]{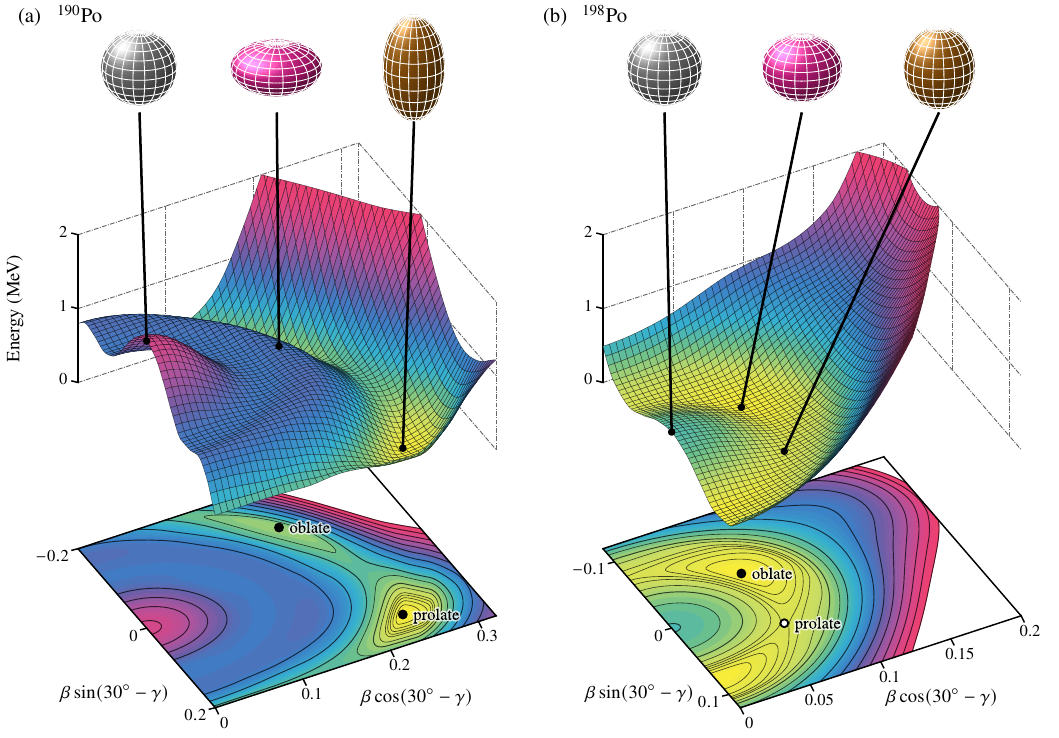}
\caption{Potential-energy surfaces of (a) \nuc{190}{Po} and (b) \nuc{198}{Po}
as functions of the quadrupole deformation $\beta$ and the triaxiality
$\gamma$, calculated with the Gogny D1S interaction~\cite{Berger1991}, with the
contour maps shown below. The dots mark the lowest points on the oblate
($\gamma=60^\circ$) and prolate ($\gamma=0$) axes, the open one being a saddle
point. The corresponding nuclear shapes and the spherical one are drawn above
with enlarged deformations. Note the different ranges of $\beta$ in the two
panels.}
\label{fig:pes}
\end{figure*}

Establishing a quantitative relation between hindrance factors and
configuration mixing requires a microscopic description of the
\mbox{$\alpha$}-formation amplitude, as developed for decays between deformed
nuclei~\mbox{\cite{DelionLiotta1997,DelionLiotta1998}} and to intruder \mbox{$0^+$}
states~\mbox{\cite{Delion1995,Delion1996,Karlgren2006}} from the pairing wave
functions of the parent and daughter. For a transition between two deformations, the formation
amplitude contains, besides the pair-transfer
amplitudes~\mbox{\cite{Karlgren2006}}, the overlap of the parent and daughter
pairing vacua~\mbox{\cite{Karlgren2006,Delion2014}}, which is governed by the occupation of the
levels close to the Fermi surface and is therefore sensitive to the
treatment of pairing. In previous studies of the $Z=82$ region, the parent nucleus has been
placed at a single deformation~\cite{Karlgren2006,Delion2014}. However, the
potential-energy surfaces of the light Po isotopes are
soft~\mbox{\cite{Delaroche2010,Yao2013}}, in line with the early departure from
sphericity observed in their charge radii~\mbox{\cite{Cocolios2011}}. As
illustrated in Fig.~\ref{fig:pes}(a), the oblate and prolate minima of
\nuc{190}{Po} differ in energy by only about $0.2$~MeV and are separated by a
low barrier, so that the ground state can spread over markedly different shapes.
In \nuc{198}{Po}, by contrast, only a flat valley close to sphericity remains
[Fig.~\ref{fig:pes}(b)]. The resemblance of the parent to the daughter states,
and hence the hindrance factor, is therefore expected to change along the chain.
A single deformation does not account for this spread of shapes, and going beyond
it requires a collective wave function of the parent~\cite{Karlgren2006}, with which the
formation probability has not been evaluated.
Moreover, the pairing vacua used so far are Bardeen--Cooper--Schrieffer (BCS)
states without a definite particle number. The coexisting $0^+$ states of the
Pb daughters differ in the number of proton pairs excited across the $Z=82$
gap, where the pairing correlations are weak and single-particle levels cross
at the Fermi surface~\mbox{\cite{Dietrich1964,RingSchuck1980}}, so that these
configurations are more sharply defined with number-conserving
pairing~\mbox{\cite{DeanHJ2003,Sheikh2021}}, which has recently been applied to
the formation amplitudes of ground-state decays~\mbox{\cite{WuXu2026}}.

In the present work, the microscopic formation probability is calculated as
a function of the parent deformation and averaged over the collective ground
state of a five-dimensional quadrupole
Hamiltonian~\mbox{\cite{Bohr1952,KumarBaranger1967,Delaroche2010}} for the chain
\nuc{190-198}{Po}. The admixture of deformed shapes in the parent then
follows from the potential-energy surface and the collective inertia rather
than from amplitudes adjusted to the decay data. To describe the
configurations at the $Z=82$ gap with a definite particle number, the pairing
vacua are obtained by variation after particle-number projection (VAP). A BCS
calculation that differs only in the pairing vacua is carried out for
comparison. The decay of \nuc{190}{Po} to
\nuc{186}{Pb}, which has three coexisting $0^+$
states~\cite{Andreyev2000}, is examined first as a function of the daughter
deformation, to illustrate the sensitivity of the formation probability to
deformation. Subsequently, the hindrance factors along the chain \nuc{190-198}{Po} are
calculated with the collective parent. In this way, the measured rise of the hindrance factors from
\nuc{190}{Po} to \nuc{198}{Po} is traced to the shape fluctuations of the
parent ground state, irrespective of the treatment of pairing.

\textit{Theoretical framework.}---The calculation combines the microscopic
$\alpha$-formation probability of a transition between two deformed pairing
vacua with a collective wave function of the parent. The former is
approximately the product of
the probability that a proton pair and a neutron pair form an $\alpha$
particle and the probability that the remaining nucleons of the parent are
found in the daughter vacuum~\cite{DelionBook2010,Delion2014}. The formation probability is described first, for BCS and for
number-projected pairing vacua, and the collective wave function thereafter.

The whole calculation starts from the single-particle energies and wave
functions of an axially deformed Woods--Saxon (WS) potential with the universal
parameters~\cite{Dudek1981,Cwiok1987}, since they determine the pairing
amplitudes and the pair-transfer amplitudes. The nuclear surface that defines
the potential is
\begin{equation}
R(\theta)=cR_0\bigl[1+\beta_2Y_{20}(\theta)+\beta_4Y_{40}(\theta)\bigr] ,
\label{eq:shape}
\end{equation}
where \mbox{$R_0$} is the radius of the spherical nucleus, \mbox{$c$} ensures volume conservation, \mbox{$\beta_2>0$} (\mbox{$<0$}) for prolate
(oblate) shapes, and \mbox{$\beta_4$} minimizes the liquid-drop energy at each
\mbox{$\beta_2$}. The potential is diagonalized in a spherical harmonic-oscillator
(HO) basis with \mbox{$\Nsh\le11$} major shells, common to all shapes, so that the
overlaps between parent and daughter orbitals are evaluated in one basis.

The parent $0^+$ state is written as a proton pair and a neutron pair
created on the daughter pairing vacuum
$|\Phi_D\rangle$~\cite{DelionBook2010},
\begin{equation}
|P\rangle=\sum_{m>0}X_{\pi m}\,a^\dagger_{\pi m}a^\dagger_{\pi\bar m}
\sum_{m'>0}X_{\nu m'}\,a^\dagger_{\nu m'}a^\dagger_{\nu\bar m'}\,|\Phi_D\rangle ,
\label{eq:fact}
\end{equation}
where $a^\dagger_{\tau m}$ creates a proton ($\tau=\pi$) or a neutron
($\tau=\nu$) in the orbital $m$, $\bar m$ denotes the time-reversed orbital,
and $X_{\tau m}$ are the pair-transfer amplitudes. When the parent and the
daughter have different deformations, a parent orbital \mbox{$k$} overlaps with
several daughter orbitals, and the pair-transfer amplitude between the two
vacua~\cite{DelionBook2010,Karlgren2006} is taken as the coherent sum over all daughter orbitals \mbox{$j$},\begin{equation}
X_k = v^P_k\sum_j C_{kj}^2\,u^D_j ,\qquad
C_{kj}=\langle\psi^P_k|\psi^D_j\rangle ,
\label{eq:xcoh}
\end{equation}
where $v^P_k$ is the occupation amplitude of the parent orbital, $u^D_j$ the
vacancy amplitude of the daughter orbital, and $C_{kj}$ the overlap of the
two single-particle wave functions. Note that the amplitude reduces to \mbox{$X_k=v^P_ku^D_k$}
when the two sets of orbitals coincide~\mbox{\cite{DelionBook2010}}. To form the $\alpha$ particle,
the amplitudes \mbox{$X_k$} are recoupled to the relative and center-of-mass motion
of the four nucleons and projected onto the internal state of the \mbox{$\alpha$}
particle, which yields the coefficients \mbox{$W_{NL}$} of the formation amplitude
in a basis of HO states \mbox{$NL$} of the \mbox{$\alpha$}-particle center of
mass~\mbox{\cite{DelionBook2010}}. The $\alpha$-formation probability then reads
\begin{equation}
S=\sum_{NL}W_{NL}^2=\Sbare\,\bigl|\PD\bigr|^2 ,
\label{eq:S}
\end{equation}
where \mbox{$\PD$} is the overlap of the parent and daughter vacua, which
factorizes out of all \mbox{$X_k$}~\mbox{\cite{DelionBook2010,Delion2014}}, and \mbox{$\Sbare$}
is the formation probability obtained with this overlap set to unity. For BCS vacua, \mbox{$\PD$} is the product of
\mbox{$u^P_mu^D_m+v^P_mv^D_m$} over the paired levels \mbox{$m$}, where the parent and
daughter levels of given isospin, parity, and angular-momentum projection
$\Omega$ are matched in order of increasing energy~\mbox{\cite{Delion2014}}. Evidently, the formation
probability \mbox{$S$} depends on the deformations of both the parent and the daughter. Accordingly, the
hindrance factor \mbox{$\Hth=S_{\mathrm{g.s.}}/S_{\mathrm{exc}}$}
compares the formation probabilities for the decays of the parent to the
ground state and to the excited \mbox{$0^+$} state of the daughter~\mbox{\cite{Delion2014}}.

Since a BCS vacuum has no definite particle number, the proton and neutron
vacua are also obtained separately by variation after particle-number
projection~\cite{Dietrich1964,RingSchuck1980}. For a BCS-type
trial state $|\Phi\rangle$, the occupation amplitudes minimize the energy of
the number-projected state,
\begin{equation}
E=\frac{\langle\Phi|HP_{N_\tau}|\Phi\rangle}{\langle\Phi|P_{N_\tau}|\Phi\rangle} ,
\label{eq:EN}
\end{equation}
where the operator \mbox{$P_{N_\tau}$} projects onto the number \mbox{$N_\tau$} of protons or neutrons
and is evaluated exactly as a discrete sum over gauge angles. The vacuum of definite particle number is then
\mbox{$P_{N_\tau}|\Phi\rangle$}. The
VAP calculation uses the pairing Hamiltonian
\begin{equation}
H=\sum_k\varepsilon_k\bigl(a^\dagger_k a_k+a^\dagger_{\bar k}a_{\bar k}\bigr)
-\sum_{kl}\bigl(G_0+G_2\,q_kq_l\bigr)\,a^\dagger_k a^\dagger_{\bar k}a_{\bar l}a_l ,
\label{eq:H}
\end{equation}
with the WS energies \mbox{$\varepsilon_k$}, the monopole strength \mbox{$G_0$}, and the
doubly stretched quadrupole moments \mbox{$q_k=\langle k|Q''_{20}|k\rangle$}, the
strength \mbox{$G_2$} following from the monopole gap in the Sakamoto--Kishimoto
prescription~\mbox{\cite{SakamotoKishimoto1989,SakamotoKishimoto1990,RagnarssonBroglia1976,XuSatulaWyss2000}}.

In the BCS calculation, the monopole strength \mbox{$G_0$} is fixed by the gap
equation of a uniform-level model with the average gap
\mbox{$\bar\Delta=3.3\,N_\tau^{-1/3}$}~MeV. Because this
strength is defined through the BCS gap
equation~\cite{Hupin2012}, the VAP calculation adopts a recalibrated
monopole strength, fixed such that the projected three-point odd--even mass
difference~\cite{Satula1998} of the same uniform model equals $\bar\Delta$. It should be noted that the BCS
calculation uses monopole pairing only, with the particle number restored approximately by the Lipkin--Nogami method~\mbox{\cite{Lipkin1960,Nogami1964}}.

With number-projected vacua, the overlap and the pair-transfer amplitudes
are restricted to a definite number of
pairs~\mbox{\cite{Dietrich1964,RingSchuck1980}}. The overlap between the projected wave functions is given by
\begin{equation}
O_n=\frac{F^{(n)}_{PD}}{\bigl(F^{(n)}_{PP}\,F^{(n)}_{DD}\bigr)^{1/2}} ,\quad
F^{(n)}_{AB}=[z^n]\prod_m\bigl(u^A_m u^B_m+z\,v^A_m v^B_m\bigr) ,
\label{eq:ovpnp}
\end{equation}
where \mbox{$n$} is the number of pairs in the daughter and \mbox{$[z^n]$} retains the terms with \mbox{$n$} pairs, whereas the sum over all \mbox{$n$}
gives the BCS product overlap. Since the parent contains one pair more than the daughter, each amplitude of
Eq.~(\ref{eq:xcoh}) becomes
\begin{equation}
\widetilde X_k=X_k\,f_k\,
\frac{F^{(n)}_{PD,k}}{F^{(n)}_{PD}}
\left(\frac{F^{(n)}_{PP}}{F^{(n+1)}_{PP}}\right)^{1/2} ,
\label{eq:xpnp}
\end{equation}
where \mbox{$f_k=u^P_ku^D_k+v^P_kv^D_k$} and \mbox{$F^{(n)}_{PD,k}$} is the quantity \mbox{$F^{(n)}_{PD}$} of
Eq.~(\ref{eq:ovpnp}) with the level \mbox{$k$} omitted from the product, so that \mbox{$n$} pairs remain in
the other levels of both nuclei. The square root normalizes the parent with
\mbox{$n+1$} pairs, and \mbox{$f_k$} ensures the BCS limit. The formation probability of Eq.~(\ref{eq:S}) is
then evaluated with \mbox{$\widetilde X_k$} and \mbox{$O_n$}, with both the pair
transfer and the overlap connecting states of definite particle number. The BCS and
the projected calculations are thus based on the same single-particle states and the same
recoupling to the $\alpha$ particle and differ only in the treatment of pairing.

Since the potential-energy surfaces of the light Po isotopes are
soft~\mbox{\cite{Delaroche2010,Yao2013}}, the parent is not
confined to a single deformation but fluctuates in shape. Its ground
state is therefore described by the lowest \mbox{$L=0$} eigenfunction
\mbox{$\psi(\beta,\gamma)$} of the five-dimensional (5D) quadrupole collective
Hamiltonian~\mbox{\cite{Bohr1952,KumarBaranger1967}}. With equal vibrational masses \mbox{$B_{\beta\beta}=B_{\gamma\gamma}=B$}, \mbox{$B_{\beta\gamma}=0$}, and the
moments of inertia of irrotational flow built from the same mass,
\mbox{$\mathcal{J}_\kappa=4B\beta^2\sin^2(\gamma-2\pi\kappa/3)$}~\mbox{\cite{Bohr1952}}, the Pauli
prescription~\mbox{\cite{KumarBaranger1967,Libert1999,Delaroche2010,Niksic2009,Prochniak2009}} gives
the volume element \mbox{$d\tau=B^{5/2}\beta^4|\sin3\gamma|\,d\beta\,d\gamma$} and,
for \mbox{$L=0$},\begin{equation}
\begin{split}
H_{\mathrm{coll}}=-\frac{\hbar^2}{2B^{5/2}}\biggl[&\frac{1}{\beta^4}\frac{\partial}{\partial\beta}\,\beta^4B^{3/2}\,\frac{\partial}{\partial\beta}{}+{}\\
&\frac{1}{\beta^2\sin3\gamma}\frac{\partial}{\partial\gamma}\,\sin3\gamma\,B^{3/2}\,\frac{\partial}{\partial\gamma}\biggr]+V .
\end{split}
\label{eq:Hcoll}
\end{equation}
The potential \mbox{$V$} and the mass \mbox{$B$} are obtained from axially
symmetric constrained Hartree--Fock--Bogoliubov (HFB) calculations with the
Gogny D1S interaction~\mbox{\cite{Berger1991}}, performed with the code
HFBTHO~\mbox{\cite{Marevic2022}} with 16 oscillator shells for \mbox{$\beta\le0.40$}, the mass being
evaluated in the perturbative cranking approximation of adiabatic
time-dependent HFB theory. The D1S interaction overestimates the neutron pairing near sphericity, where its lowest neutron quasiparticle energy \mbox{$E_n$} exceeds the odd--even mass difference \mbox{$\Delta_n$} obtained from the measured masses~\mbox{\cite{Wang2021}}. Since the cranking mass scales roughly as \mbox{$\Delta^{-2}$} with the pairing gap \mbox{$\Delta$}~\mbox{\cite{Brack1972,BertschFlocard1991}}, the neutron part of the mass, whose share is taken from the D1S mass itself, is multiplied here by \mbox{$(E_n/\Delta_n)^2$}. Note that the HFB deformation \mbox{$\beta$}, defined by the mass quadrupole moment, differs from the quadrupole parameter \mbox{$\beta_2$}, which specifies the surface of the WS potential and labels the formation amplitudes. Each WS state is therefore placed at the \mbox{$\beta$} at which the HFB solution has the same proton quadrupole moment. As the HFB calculations are restricted to axial shapes, \mbox{$V$} and \mbox{$B$} are interpolated linearly in \mbox{$\cos3\gamma$}~\mbox{\cite{Fleischer2004}} between the prolate (\mbox{$\gamma=0$}) and oblate (\mbox{$\gamma=60^\circ$}) axes. The resulting potential is shown in Fig.~\ref{fig:pes} for \nuc{190,198}{Po}.

In the Pb daughters, on the other hand, the spherical, oblate, and prolate $0^+$ states correspond to different numbers of proton pairs excited across the $Z=82$ shell gap~\cite{HeydeWood2011,Andreyev2000}. Each of them is therefore represented by the pairing vacuum at the corresponding minimum of the potential energy. The amplitudes from different parent deformations are assumed not to interfere in this study. The formation probability of a decay to the daughter state
\mbox{$t$} is then the average over the parent ground state,
\begin{equation}
\bar S_t=\int|\psi|^2S_t(\beta,\gamma)\,d\tau ,
\label{eq:S5d}
\end{equation}
with the normalization \mbox{$\int|\psi|^2d\tau=1$}. Here \mbox{$S_t(\beta,\gamma)$} is the projected formation probability for a parent at the deformation \mbox{$(\beta,\gamma)$}. Because it varies over orders of magnitude, its logarithm is interpolated between the axial shapes in the same way as \mbox{$V$} and \mbox{$B$}. The hindrance factor follows as \mbox{$\Hth=\bar S_{\mathrm{g.s.}}/\bar S_{\mathrm{exc}}$}, with \mbox{$t=\mathrm{g.s.}$} and \mbox{$\mathrm{exc}$} for the ground and the excited \mbox{$0^+$} state of the daughter.

\begin{figure}[t]
\includegraphics[width=\columnwidth]{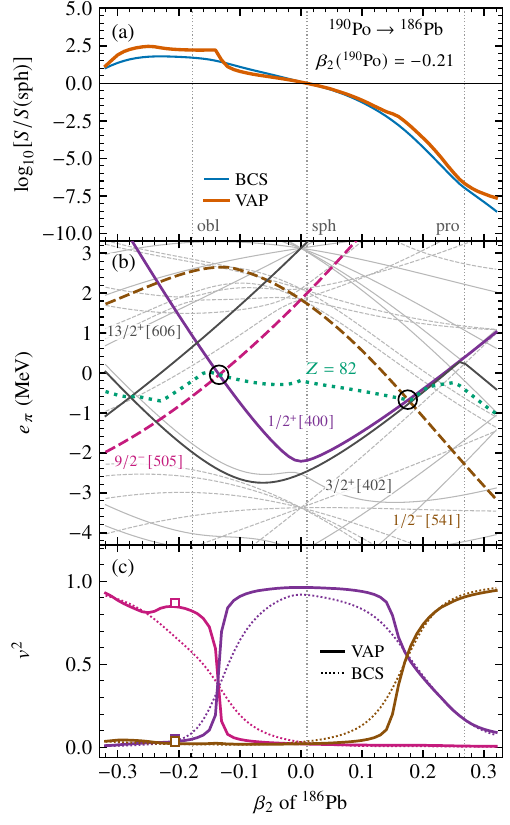}
\caption{Alpha decay of \nuc{190}{Po}, with $\beta_2=-0.21$, to \nuc{186}{Pb} as a
function of the daughter deformation. (a) Logarithm of the $\alpha$-formation probability $S$ in the BCS and VAP calculations relative to its value at the spherical minimum. (b) Proton single-particle levels of \nuc{186}{Pb} with positive
(solid) and negative (dashed) parity. The green dotted curve represents the $Z=82$
Fermi surface, and circles mark the two crossings. (c) Occupation probabilities of the crossing orbitals in \nuc{186}{Pb} from the VAP (solid) and
BCS (dotted) calculations. The squares show the VAP values for the parent \nuc{190}{Po}, and the vertical lines mark
the minima of \nuc{186}{Pb}.}
\label{fig:sweeppo}
\end{figure}

\textit{Parent at a single deformation.}---The selectivity of $\alpha$ decay to
coexisting shapes originates in the formation amplitude, which connects the
intrinsic configuration of the parent with that of each daughter state. The
decay of \nuc{190}{Po} to \nuc{186}{Pb}, whose three lowest $0^+$ states are
spherical, oblate, and prolate~\cite{Andreyev2000}, is particularly suited to
examine this selectivity. With the parent placed at the minimum of its
potential energy, as in previous
calculations~\cite{Karlgren2006,Delion2014}, the formation probability is
evaluated as a function of the daughter deformation. On the potential-energy surface of the same WS model with VAP pairing, the ground state of
\nuc{190}{Po} lies at $\beta_2=-0.21$ and the three minima of \nuc{186}{Pb}
at $\beta_2=0.01$, $-0.18$, and $0.27$. As shown in
Fig.~\ref{fig:sweeppo}(a), the formation
probability is largest when the daughter deformation is close to that of the
parent, and it decreases by about ten orders of magnitude over the scanned
range toward the prolate side. This decrease arises
almost entirely from the overlap, whereas $\Sbare$ varies by only about one order of magnitude. Note that the formation
probability varies by less than a factor of two for
$-0.28\le\beta_2\le-0.14$, where the overlap with the oblate parent is largest.

The overlap compares the occupation of the single-particle levels in the two
nuclei and is therefore sensitive to any rearrangement of the levels at the
Fermi surface. In the Pb daughters such a rearrangement is the microscopic
origin of shape coexistence, since the deformed $0^+$ states arise from proton
pairs promoted across the $Z=82$ gap into orbitals that are lowered in energy
by deformation~\cite{HeydeWood2011,Andreyev2000}. To identify where this
rearrangement occurs, the proton levels of \nuc{186}{Pb} are shown in
Fig.~\ref{fig:sweeppo}(b) as a function of the deformation. With
increasing oblate deformation, the $9/2^-[505]$ orbital, which originates from
the $1h_{9/2}$ shell above the $Z=82$ gap, decreases in energy and crosses the
$1/2^+[400]$ orbital from the $3s_{1/2}$ shell at $\beta_2\approx-0.13$. Beyond
this crossing, a proton pair is promoted from the $1/2^+$ to the $9/2^-$
orbital, which corresponds to the two-particle two-hole intruder
configuration~\cite{HeydeWood2011,Andreyev2000}. While the level crossing
determines where the configuration changes, the pairing correlations determine
how sharply it does so, as revealed by the occupation probabilities $v^2$ in
Fig.~\ref{fig:sweeppo}(c). In the BCS calculation, $v^2$ of the two orbitals
varies smoothly through the crossing, so that the closed-shell and intruder
configurations are mixed over an interval of about $0.1$ in $\beta_2$. In the
VAP calculation, by contrast, this mixing is strongly suppressed, and the two
orbitals exchange their occupation within about $0.01$. This contrast
originates from particle-number conservation. With the proton number fixed at
$Z=82$, the filling of one orbital requires the emptying of the other, and the
daughter keeps a well-defined configuration, whereas the BCS vacuum conserves
the number only on average.

Interestingly, the sharp exchange of the proton pair between the $1/2^+$ and
$9/2^-$ orbitals in the VAP calculation manifests itself in the formation
probability as a kink at
$\beta_2\approx-0.13$ in Fig.~\ref{fig:sweeppo}(a), where $\log_{10}S$ drops by
$0.67$ toward sphericity, compared with only $0.09$ in the BCS calculation.
On the oblate side of this
kink, the $9/2^-$ orbital remains occupied down to the minimum of
\nuc{186}{Pb}, where $v^2=0.82$ is close to $0.87$ in the parent, which suggests that the oblate $0^+$ state and the \nuc{190}{Po}
ground state share the same proton intruder configuration.
On the prolate side, the $1/2^-[541]$ orbital from the same $1h_{9/2}$ shell
crosses the $1/2^+[400]$ orbital at $\beta_2\approx0.18$, where the
configuration changes more gradually. At the prolate minimum, by contrast,
the proton pair occupies the $1/2^-$ orbital with $v^2=0.91$, whereas this
orbital is nearly empty in the parent, with $v^2=0.04$. The prolate state is
thus also a proton intruder configuration, but one that differs from that of
the parent. The
decrease of $S$ toward this minimum, however, stems mainly from the neutrons,
whose part of $\log_{10}|\PD|^2$ falls by $5.9$, compared with $1.5$
for protons. Overall, it is the proton intruder configuration shared with the parent that favors the oblate state,
whereas the prolate state is hindered mainly by the neutron overlap.
As a result, the $\alpha$ decay of the oblate parent \nuc{190}{Po} is selective,
proceeding readily to the oblate state of \nuc{186}{Pb} but only weakly to the
prolate state.

This selectivity is tested against the seven hindrance factors
measured for the decays of \nuc{188-198}{Po} to the oblate and prolate $0^+$
states of the Pb daughters~\cite{WautersPRL1994,Andreyev2000,VandeVel2003}. For a parent fixed at its
potential-energy minimum, the VAP calculation
reproduces which decays are favored in \nuc{188-192}{Po} but strongly
overestimates the magnitudes, with $\log_{10}\Hth=-2.22$ and $6.66$ for the
oblate and prolate states in \nuc{190}{Po}, compared with the measured $-0.24$
and $0.38$. For the decay to the oblate state, the calculated hindrance factor
also jumps between \nuc{192}{Po} and \nuc{194}{Po}, far more than measured. These deviations
originate from the overlap, which changes the hindrance factor by about one
order of magnitude for a change of only $0.03$ in the parent deformation. Moreover,
the potential-energy minima of Po at different deformations are nearly
degenerate, lying within about $0.7$~MeV of one another, so that the ground
state is not confined to any one of them. Consequently, a single deformation
cannot represent the parent, and the spread of its
ground state over the deformations has to be taken into account.

\begin{figure}[t]
\includegraphics[width=\columnwidth]{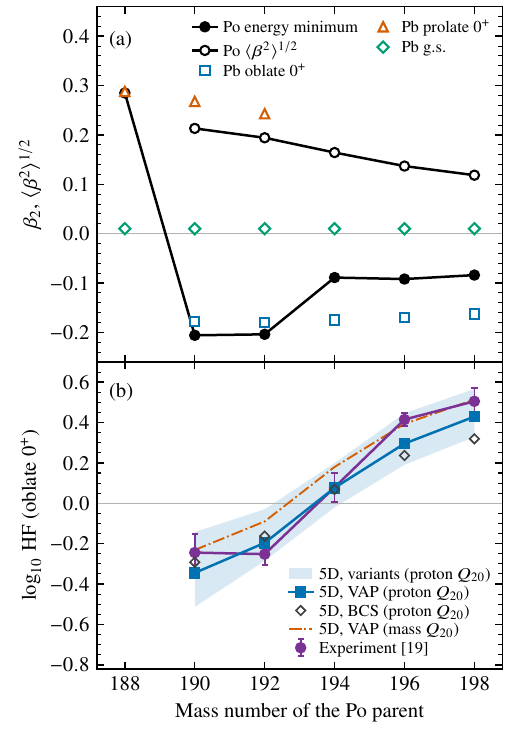}
\caption{Alpha decays of \nuc{188-198}{Po} to the coexisting $0^+$ states of
the Pb daughters. (a) Calculated deformations of the potential-energy minima of the Po ground states
and of the Pb ground and excited $0^+$ states, and rms deformation $\langle\beta^2\rangle^{1/2}$ of the five-dimensional (5D) parent ground state. The energy minima carry the sign of $\beta_2$, negative for oblate shapes, whereas the rms deformation is positive by definition and includes the zero-point motion. (b) $\log_{10}\Hth$ of \nuc{190-198}{Po} for the oblate $0^+$ states from the 5D average
with VAP and with BCS amplitudes.
The band shows the range of the VAP calculations with the varied ingredients discussed in the text. The dash-dotted
line shows the 5D average with the mass quadrupole moments matched,
and the experimental values are taken from Ref.~\cite{VandeVel2003}.}
\label{fig:chain}
\end{figure}

\textit{Collective parent along the Po chain.}---The near degeneracy of the
potential-energy minima in the neutron-deficient Po isotopes turns the shape of the parent from a fixed parameter into a dynamical
degree of freedom. Physically, the spread of the ground state over the shapes reflects
the balance between the confining potential energy and the zero-point motion
governed by the collective inertia. This balance is naturally described by the
5D quadrupole collective
Hamiltonian~\cite{Bohr1952,KumarBaranger1967,Delaroche2010}, which also
includes the triaxial shapes that connect the oblate and prolate minima. In this picture, the $\alpha$ decay to each daughter
state probes mainly the part of the ground state that resembles this
daughter state in shape, and the formation probability is therefore averaged
over the ground state.

The calculated ground states are indeed spread over a wide range of shapes,
with $90\%$ of the probability at $0.12\le\beta\le0.28$ in \nuc{190}{Po} and
$0.06\le\beta\le0.17$ in \nuc{198}{Po}. Correspondingly, the rms deformation
$\langle\beta^2\rangle^{1/2}=\bigl(\int|\psi|^2\beta^2\,d\tau\bigr)^{1/2}$ decreases smoothly from $0.21$ in \nuc{190}{Po} to $0.12$ in \nuc{198}{Po}, as shown in
Fig.~\ref{fig:chain}(a), whereas the
potential-energy minimum jumps between \nuc{192}{Po} and \nuc{194}{Po}. The parent is
thus soft, with a zero-point energy larger than the energy difference between
the lowest points on the oblate and prolate axes of the D1S potential energy (see Fig.~\ref{fig:pes}), so that no single
shape dominates in this calculation. Averaged over these
shapes, $\log_{10}\Hth$ for the
decay to the oblate state rises by $0.77$ from \nuc{190}{Po} to
\nuc{198}{Po}, compared with $0.75$ measured, as shown in
Fig.~\ref{fig:chain}(b). Importantly, the rise along the chain is robust against the
matching of the WS and HFB deformations. When the mass quadrupole moment is
matched instead of the proton one, the values become slightly higher
[dash-dotted line in Fig.~\ref{fig:chain}(b)]. This shift originates from the
neutrons, whose radius in the WS potential exceeds that of D1S, so that the
same surface deformation yields a larger neutron quadrupole moment. The mass
matching therefore serves as an upper limit, for which the rise of $0.75$
remains nearly unchanged. The mass correction likewise affects mainly the
overall level. Moreover, a similar rise
of $0.61$ is obtained with BCS amplitudes, which indicates that the improvement over the
single-minimum calculation stems from the spread of the parent rather than
from the projection. Such a spread of the parent is in agreement
with the collective wave functions used to interpret the charge
radii~\mbox{\cite{Cocolios2011}} and with earlier studies, in which
the trend of the hindrance factors was interpreted in terms of deformed configurations admixed in the
parent~\mbox{\cite{VandeVel2003,Delion1996,GarciaRamos2015}}. Beyond this agreement, the deformed
components emerge here directly from the collective motion of the parent, and
the measured rise is reproduced with no parameter adjusted to decay data.
Within this description, the increase of the
hindrance factor with neutron number can be traced to the gradual
contraction of the soft parent toward sphericity, in line with the
potential-energy surfaces in Fig.~\ref{fig:pes}.

For the decays to the prolate $0^+$ states, the 5D average brings the
calculated values much closer to experiment. In \nuc{190}{Po},
$\log_{10}\Hth$ decreases from $6.66$ for the single deformation to $0.82$,
compared with $0.38(16)$ measured, and the decay of \nuc{192}{Po} is hindered
as observed, although the value of $1.05$ remains below the measured lower
limit of $1.7$. In \nuc{188}{Po}, however, the decay to the prolate state is
measured to be favored, with $\log_{10}\Hth=-1.10(16)$, whereas the calculation
gives $0.62$, since the prolate component of the 5D ground state is too small.
The prolate part of this ground state alone yields $-1.43$, close to
experiment, which indicates that the formation amplitudes contain the observed
preference. Moreover, a larger collective mass
enhances the prolate component. The decays to the prolate
states thus provide a sensitive probe of the shape composition of the parent.
On the other hand, the shape assignment of the $0^+_2$ states in the daughters
\nuc{186,188}{Pb} is still under discussion. They are labeled oblate here, as in
Ref.~\cite{Karlgren2006}, whereas recent in-beam measurements suggest a
predominantly prolate character~\cite{Ojala2022,Papadakis2024}. The rise from
\nuc{194}{Po} to \nuc{198}{Po}, which is not affected by this question, amounts
to $0.35$ in the calculation, compared with $0.43$ measured.

Since the present description contains no parameter adjusted to decay data, its
robustness is examined through the influence of each ingredient that
determines the spread of the parent. For this purpose, the collective mass and
its correction, the volume element, the deformation scale and range, the
zero-point energy~\cite{Delaroche2010}, and the
interaction~\cite{Goriely2009} are varied one at a time. Most of these
variations shift the hindrance factors by only about $0.1$. The collective
mass, by contrast, mainly affects the rise, as a larger mass confines the
heavier isotopes more closely to sphericity. In all cases the hindrance factor
increases along the chain, with a rise between $0.56$ and $1.08$. The increase
thus emerges as a robust feature of the soft parent, while the choice of
ingredients mainly sets the overall level within a few tenths. Beyond this internal consistency, the
calculated spread of the parent can be tested directly against observables
other than $\alpha$ decay.

\begin{figure}[t]
\includegraphics[width=\columnwidth]{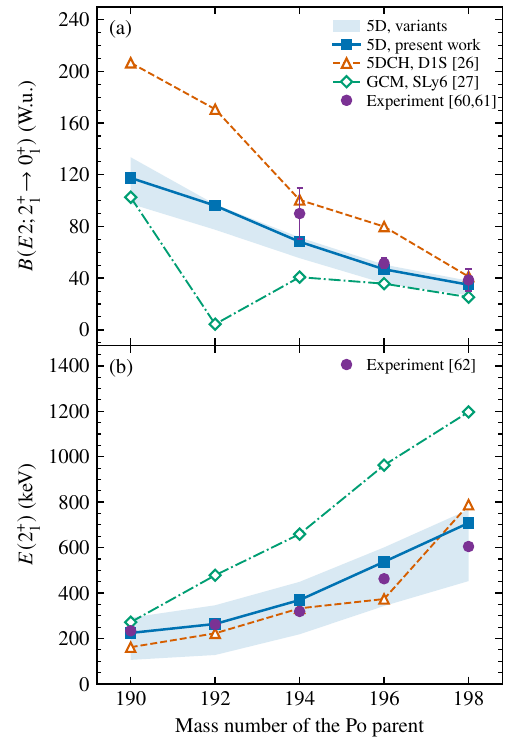}
\caption{Quadrupole properties of \nuc{190-198}{Po}. (a) Reduced transition
probabilities $B(E2;2^+_1\to0^+_1)$ and (b) energies of the $2^+_1$ states, calculated with the same 5D Hamiltonian as the
hindrance factors. The band shows the range of the calculations with the same
varied ingredients as in Fig.~\ref{fig:chain}(b).}
\label{fig:e2}
\end{figure}

\textit{Quadrupole properties of the parent.}---The low-lying
quadrupole excitations of a soft nucleus carry direct information on the shape
fluctuations of its ground state. The transition probability
$B(E2;2^+_1\to0^+_1)$ reflects the mean square deformation~\cite{Kumar1972},
since this transition carries about $95\%$ of the total $E2$ strength from the
ground state, whereas the energy of the $2^+_1$ state is governed by the
collective inertia. Both quantities are electromagnetic or spectroscopic in
nature and involve neither the formation amplitude nor the structure of the
daughter. They are obtained here from the same Hamiltonian as the hindrance
factors, with the bare proton charge and no parameter adjusted to either set
of data, and therefore provide an independent test of the parent.

As shown in Fig.~\ref{fig:e2}(a), the calculated $B(E2)$ decreases smoothly
from \nuc{190}{Po} to \nuc{198}{Po}, following the contraction of the parent
toward sphericity, and agrees with the values measured for
\nuc{194-198}{Po}~\cite{Grahn2006,Kesteloot2015} within about one standard
deviation. For comparison, Fig.~\ref{fig:e2} includes two other microscopic
calculations, a 5D Hamiltonian with the same D1S interaction, triaxial HFB
solutions, and Thouless--Valatin moments of inertia~\cite{Delaroche2010}, and
the mixing of projected axial configurations with the SLy6
interaction~\cite{Yao2013}. All three describe the ground state as a
superposition of shapes, and the present results lie closest to the data
overall.

The energy of the $2^+_1$ state, on the other hand, is largely governed by the
moment of inertia of the parent. As the deformation decreases along the chain
[see Fig.~\ref{fig:chain}(a)], the moment of inertia becomes smaller and the
$2^+_1$ energy rises. The calculated energies in Fig.~\ref{fig:e2}(b) reproduce the
measured increase along the chain~\cite{ENSDF}, agreeing within about $4\%$ in
\nuc{190,192}{Po} and lying about $16\%$ higher in \nuc{194-198}{Po}. Most of
this deviation is connected with the correction of the mass for the neutron
pairing, which draws the ground state of the heavier isotopes toward sphericity.
Without this correction, the energies agree with experiment within about $8\%$,
while the $B(E2)$ values remain within about one standard deviation and the rise
of the hindrance factors persists. Both the magnitude of the $B(E2)$ values and the trend of the
$2^+_1$ energies along the chain support the calculated spread of the parent,
from which the rise of the hindrance factors originates.

\textit{Summary.}---In this paper, the $\alpha$ decays of the
neutron-deficient Po isotopes to the coexisting $0^+$ states of the Pb
daughters are studied with a microscopic formation probability, in which the
pairing is treated by variation after particle-number projection and the
parent by its collective ground state. With a definite particle number, the
daughter \nuc{186}{Pb} changes abruptly from the closed-shell to the intruder
configuration where the $9/2^-[505]$ and $1/2^+[400]$ proton orbitals cross at
the $Z=82$ Fermi surface. The intruder configuration shared with the parent
favors the decay of \nuc{190}{Po} to the oblate state. For a parent at a single
deformation, however, the hindrance factors deviate from experiment by up to
several orders of magnitude, since the overlap of the pairing vacua is highly
sensitive to this deformation. This is decisive in the light Po isotopes, which
are soft and not confined to one shape. The parent ground state is therefore
described by a 5D collective Hamiltonian, and the measured rise of the hindrance
factors of \nuc{190-198}{Po} to the oblate $0^+$ states is then reproduced with
no parameter adjusted to decay data. In this description, the ground state of the
parent spreads over a wide range of shapes,
and each decay probes mainly the part that resembles the daughter state. With
increasing neutron number, the parent contracts toward sphericity, which favors
the decay to the spherical ground state over that to the oblate state. A similar rise is obtained with BCS amplitudes, which
indicates that it stems from the zero-point shape fluctuations of the soft
parents. Moreover, the same Hamiltonian describes the measured $B(E2)$ values
of \nuc{194-198}{Po} without effective charges, which independently supports
the calculated spread of the parent. In conclusion, the hindrance factors
reflect both the proton configuration shared by the parent and daughter and
the zero-point motion of the parent over the coexisting shapes.

\begin{acknowledgments}
This work is supported by the National Natural Science Foundation of China
(Grant No.~12675157) and by the Stability Support Program for
Basic Research (Grant No.~WZJC202602010).
\end{acknowledgments}

\bibliography{refs}
\end{document}